# Asymmetric Information-Based Stock Trading Statistical Modeling and Data Analysis: An Information Transmission Approach

Yuan Zhao
Electrical and Computer Engineering Department
New Jersey Institute of Technology
Newark, NJ
yz847@njit.edu

Atah Abdi
Investment Strategy Group
Goldman Sachs
New York, NY
atah.abdi@gs.com

Ali Abdi
Electrical and Computer Engineering Department
New Jersey Institute of Technology
Newark, NJ
ali.abdi@njit.edu

***Abstract* — Informed trading, where some participants act on private information unavailable to others, creates information asymmetries that undermine fairness in financial markets. Several models have been developed to estimate the probability of informed trading (PIN) from trading data. While PIN quantifies the fraction of trades based on private information, it does not offer detailed insights on daily information events. In this paper, we introduce an information transmission framework to model and analyze informed trading. Within this framework, the transmission channel inputs are the underlying states of information events on trading days, while its outputs are the number of buy and sell orders. We define and calculate two parameters that shed more light on informed trading: the probability of correct estimation of various information event types and the amount of information about the event types that can be inferred from the number of buy and sell orders. Using seventeen years of trading history of over five hundred US stocks, we calculate these parameters and explore their trends, as well as their possible relations with PIN. The results demonstrate that the introduced approach complements and expands the existing methods for better understanding and characterizing information asymmetry and informed trades in financial markets.**

***Keywords — Information transmission modeling, informed trading, information asymmetry, mutual information, information event estimation.***

## I. INTRODUCTION

Informed trading has long been an active area of research in finance and financial economics, as trades based on inside information undermine fairness. To quantify this phenomenon, Easley, Kiefer, O’Hara, and Paperman introduced the EKOP model [1], which estimates the probability of informed trading by modeling daily trades. Several extension parameters and models have been proposed, including adjPIN [2], MPIN [3], VPIN [4] and VdJ model [5], which extend the EKOP model to have a better fit to the data or to calculate the probability of informed trading more accurately. Among them, the VdJ model provides improved data fitting [6] and better captures information events in real trading history. There are other information-based approaches to analyze trading decisions such as [7] that examines the role of different information sources, or [8] that studies how costly information and rational inattention to noisy information may affect trading decisions.

Typically, existing studies focus on calculating the probability of informed trading – or some variations of it – as the main performance measure. However, usually they do not look into the identification of event types and the associated estimation accuracy. To fill this gap, we propose utilizing information transmission theory and data communication principles to develop a model for information-based trading. In our model, there is a transmission channel whose inputs are the underlying states of information events on trading days, while its outputs are the number of buy and sell orders. This modeling framework enables us to introduce and compute some new parameters that can provide more details on the informed trading subject matter. Examples include the amount of information about the event types that can be inferred from the number of buy and sell orders, or probability of correct identification of various event types. These parameters are different from the probability of informed trading commonly used in the literature and provide additional insight.

The rest of this paper is organized as follows. Section II reviews the basic informed-trading EKOP model and then uses the proposed information transmission framework to conduct a new analysis. Section III presents the more complex and more realistic informed-trading VdJ model, followed by its analysis using the introduced information transmission approach. Section IV estimates the parameters of the developed information transmission model from the trading history of over 500 US stocks spanned over 17 years, and presents new insights and findings in the context of informed trading. Section V concludes the paper.

## II. INFORMATION TRANSMISSION ANALYSIS IN EKOP MODEL

The EKOP model [1] describes trading behavior under asymmetric information by assuming that, at the beginning of each trading day, there is a probability $\alpha$ that an information event occurs. The information event is either bad news with probability $\delta$ or good news with probability $1-\delta$. The Number of buy and sell orders on each day are considered to follow two independent Poisson processes, with arrival rates depending on the type of event. On no event days all trades are uninformed, and both buy and sell orders arrive with rate $\varepsilon$. On good-event days, informed traders buy the stock, resulting in a buy order arrival rate of $\mu+\varepsilon$, while sell orders remain at the

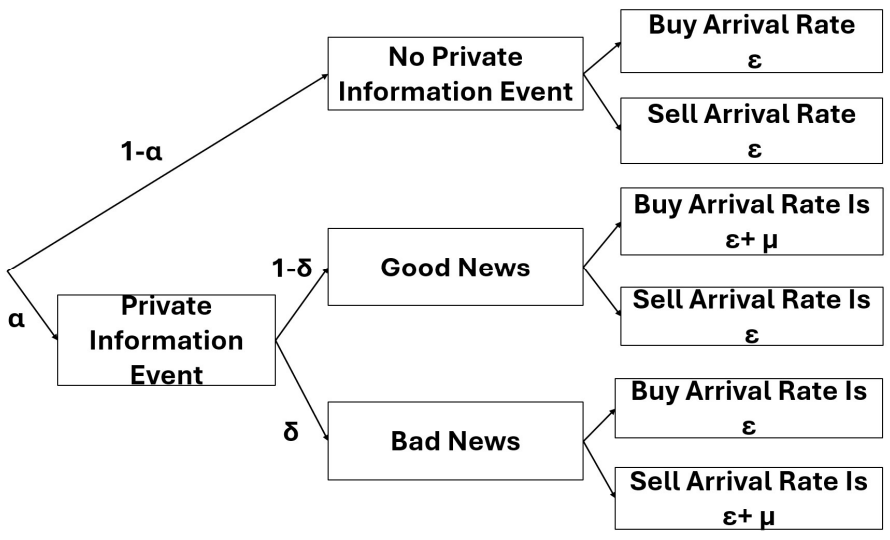

Fig. 1. Probabilistic structure of the EKOP model.

same rate of $\varepsilon$. On bad-event days, informed traders sell the stock, leading to a sell order arrival rate of $\mu + \varepsilon$, with buys arriving at the same rate of $\varepsilon$. The probabilistic structure of the model is shown in Fig. 1. This model enables the estimation of the probability of informed trading based on observed trading data, as discussed in the next subsection. A list of all the parameters of the EKOP model is provided in Table I:

TABLE I. Parameters of the EKOP model

| | |
|---|---|
| $\alpha$ | Probability of an information event |
| $\delta$ | Probability of the information event being bad news |
| $\varepsilon$ | Arrival rate of uninformed orders |
| $\mu$ | Arrival rate of informed orders |

## *A. EKOP Model Bivariate Distribution and Probability of Informed Trading*

Using Fig. 1, probabilities of different event scenarios can be obtained as follows:

$$P(\text{no event}) = 1-\alpha, \; P(\text{good}) = \alpha(1-\delta), \; P(\text{bad}) = \alpha\delta. \tag{1}$$

Let $B_t$ and $S_t$ denote the total number of buys and sells on the trading day $t$, $t = 1, 2, ..., T$, respectively. Following Fig. 1, the conditional bivariate probability mass function (PMF) of $B_t$ and $S_t$ can be written as [1]:

$$\begin{aligned}
&(B_t, S_t) \mid \text{no event} \sim g_{B_t}(b;\varepsilon) g_{S_t}(s;\varepsilon), \\
&(B_t, S_t) \mid \text{good} \sim g_{B_t}(b;\varepsilon+\mu) g_{S_t}(s;\varepsilon), \\
&(B_t, S_t) \mid \text{bad} \sim g_{B_t}(b;\varepsilon) g_{S_t}(s;\varepsilon+\mu),
\end{aligned} \tag{2}$$

where $g_Z(z;\lambda) = \exp(-\lambda)\lambda^z / z!$ is the PMF of Poisson random variable $Z$ with parameter $\lambda$. Using (1) and (2), the EKOP likelihood function for a single day $t$ can be shown to be:

$$\begin{aligned}
L_t = {} & (1-\alpha) g_{B_t}(b;\varepsilon) g_{S_t}(s;\varepsilon) \\
& + \alpha(1-\delta) g_{B_t}(b;\varepsilon+\mu) g_{S_t}(s;\varepsilon) + \alpha\delta g_{B_t}(b;\varepsilon) g_{S_t}(s;\varepsilon+\mu),
\end{aligned} \tag{3}$$

and the overall likelihood function for $T$ days is:

$$L_{\text{EKOP}} = \prod_{t=1}^{T} L_t. \tag{4}$$

This likelihood function is needed to obtain the maximum likelihood estimates of the EKOP model parameters $\{\alpha, \delta, \mu, \varepsilon\}$ from trading data. In what follows, we present the definition of the probability of informed trading (PIN), along with its formula in the EKOP model [1]:

$$\text{PIN} = \frac{\text{Expected \# of Informed Trades}}{\text{Expected \# of Total Trades}} = \frac{\alpha\mu}{\alpha\mu + 2\varepsilon}. \tag{5}$$

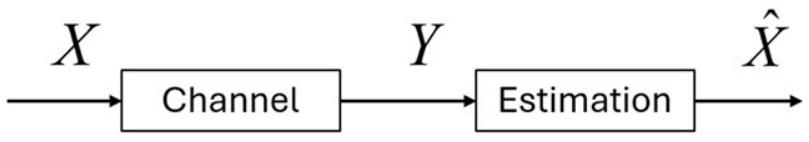

Fig. 2. Block diagram of the proposed information transmission system framework to model informed trading.

## *B. The Proposed Information Transmission Model to Analyze Informed Trading: EKOP Case Study*

As shown in Fig. 2, we propose to model informed stock trading as an information transmission system operating through a data communication channel. The input data of the channel are represented by $X \in \{-1, 0, 1\}$, where $-1$, 0, and 1 stand for bad, no, and good information events, respectively. Transmission of $X$ through the channel produces the channel output $Y = (B_t, S_t)$, which comprises the observed number of buy and sell orders, respectively. The Poisson arrival rates of $B_t$ and $S_t$ in the EKOP model are modulated or determined by the underlying information state $X$, effectively reflecting how information events influence trading activities. Finally, a communication receiver estimates the input data $X$ from the observed channel output $Y$. The estimate $\hat{X}$ obtained by an optimal receiver algorithm exhibits minimum distance from the input data $X$.

The maximum a posteriori (MAP) method is an optimal data estimator in digital communication and information transmission systems [9], since it minimizes the overall probability of error when estimating the data. The MAP estimate $\hat{X}$ for $X$ based on the observation $Y$ can be obtained as follows:

$$\hat{x} = \arg\max_{x} [P(X=x)P(Y=(b,s) \mid X=x)]. \tag{6}$$

The MAP method divides the space of the observed channel output $Y$ into several regions separated by linear or nonlinear decision boundaries. Each region corresponds to a specific value of the channel input data $X$ that exhibits the highest posterior probability. To find the MAP decision boundary between two $X$ values $x_1$ and $x_2$, the posterior probability $P(X)P(Y \mid X)$ for $x_1$ and $x_2$ should be set equal to each other:

$$P(X=x_1)P(Y \mid X=x_1) = P(X=x_2)P(Y \mid X=x_2). \tag{7}$$

For the EKOP model and using (1) and (2), the decision boundaries to distinguish between $X = -1 \text{ and } 1$, $X = 1 \text{ and } 0$, and $X = -1 \text{ and } 0$ in the buy-sell $b$-$s$ plane are derived and respectively listed in the following equations:

$$b = s + \log(\delta/(1-\delta)) / \log((\varepsilon+\mu)/\varepsilon) = s + \theta, \tag{8}$$

$$b = (\mu + \log((1-\alpha)/(\alpha(1-\delta)))) / \log((\varepsilon+\mu)/\varepsilon) = b^*, \tag{9}$$

$$s = (\mu + \log((1-\alpha)/(\alpha\delta))) / \log((\varepsilon+\mu)/\varepsilon) = s^*, \tag{10}$$

where log is the natural logarithm and $\theta$, $b^*$ and $s^*$ are three constants that depend on the model parameters.

*Probability of correct estimation of the data event X based on the fitted model:* Performance of the MAP method for data estimation can be evaluated by computing the probability of $\hat{X} = X$. In the EKOP model and for each $X = x$, $x \in \{-1, 0, 1\}$, the conditional probability of correct estimation $P_{c,x}$ can be obtained by calculating the volume under the bivariate conditional PMF in (2) and over the decision region associated with $x$ and defined by the decision boundaries given in (8)-(10):

$$
\begin{aligned}
P_{c,-1} &= \sum_{s=\lfloor s^* \rfloor+1}^{\infty} \sum_{b=0}^{\lfloor s+\theta \rfloor} g_{B_t}(b;\varepsilon) g_{S_t}(s;\varepsilon+\mu), \\
P_{c,0} &= \sum_{s=0}^{\lfloor s^* \rfloor} \sum_{b=0}^{\lfloor b^* \rfloor} g_{B_t}(b;\varepsilon) g_{S_t}(s;\varepsilon), \\
P_{c,1} &= \sum_{b=\lfloor b^* \rfloor+1}^{\infty} \sum_{s=0}^{\lfloor b-\theta \rfloor} g_{B_t}(b;\varepsilon+\mu) g_{S_t}(s;\varepsilon),
\end{aligned} \tag{11}
$$

where $\lfloor . \rfloor$ is the floor function. The overall probability of correct estimation of $X$ is the weighted average of the conditional ones in (11) using the prior probabilities given in (1):

$$
P_c = \alpha\delta P_{c,-1} + (1-\alpha)P_{c,0} + \alpha(1-\delta)P_{c,1}. \tag{12}
$$

For numerical and visual illustration of the proposed approach, we consider an example of the EKOP model with the parameters $\{\alpha,\delta,\varepsilon,\mu\} = \{0.7,0.6,50,20\}$. Fig. 3(a) shows the PMFs of the number of buy and sell orders in the EKOP model for three different information events in (1) and (2), along with the corresponding MAP decision boundaries in (8)-(10). We observe the regions associated with correct estimation of $X$ that are used to compute the overall probability of correct estimation, as well as the overlap regions among the PMFs that represent errors in estimating $X$. Using (12), the overall probability of correct estimation is calculated to be 0.87 for this parameter set. For the same parameter set, Fig. 3(b) exhibits scatter plot of the EKOP synthetic data in the buy-sell plane generated for bad, good and no events, as well as the MAP decision boundaries. We notice the presence of some data points of each event type in the decision regions of other event types that contribute to the overall $X$ estimation error probability of $1-P_c = 0.13$.

*Amount of information about the event X inferred from the number of buy and sell orders Y:* Mutual information (MI) is an information-theoretic parameter commonly used to quantify the amount of information flow from the input of a system to its output [10]. In other words, the MI measures how much information about the system input can be inferred from the observed output. When modeling informed stock trading as an information transmission system, $X \in \{-1,0,1\}$ is the input where $-1$, 0, and 1 stand for bad, no, and good information events, respectively, whereas $Y = (B_t, S_t)$ comprising the observed number of buy and sell orders, respectively, is the output. For the EKOP model, the MI between $X$ and $Y$ can be computed as follows:

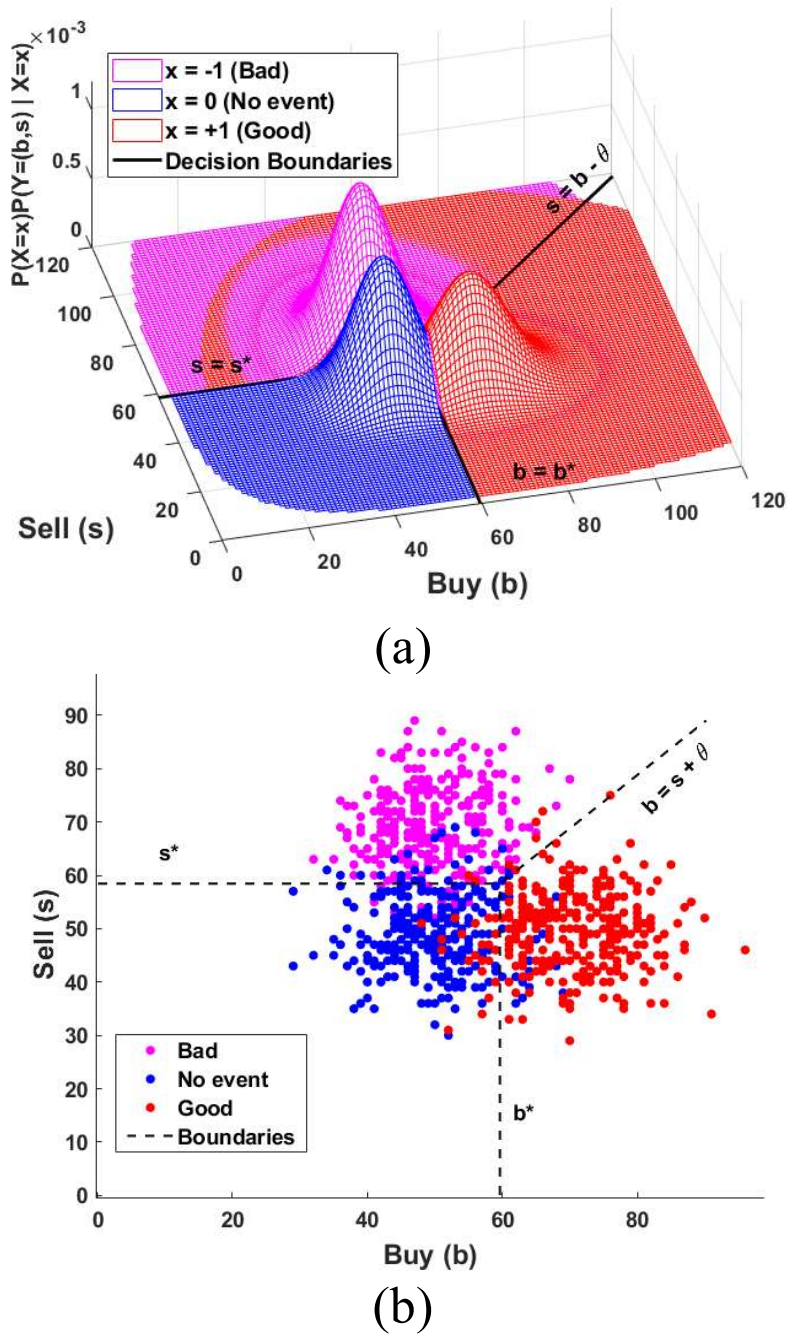

Fig. 3. (a) Probability mass functions of number of buy and sell orders in an EKOP model for three different information events and the corresponding MAP decision boundaries, (b) Scatter plot of the EKOP synthetic data in the buy-sell plane for three different information events together with the MAP decision boundaries.

$$
\begin{aligned}
I(X,Y) &= \sum_{x\in\{-1,0,1\}} \sum_{y=(0,0)}^{(\infty,\infty)} P(x)P(y\,|\,x)\log\frac{P(y\,|\,x)}{P(y)}, \\
&= \sum_{x\in\{-1,0,1\}} \sum_{b=0}^{\infty}\sum_{s=0}^{\infty} P(x)P((b,s)\,|\,x)\log\frac{P((b,s)\,|\,x)}{P((b,s))},
\end{aligned} \tag{13}
$$

where $P(x) = P(X = x)$ is given in (1), $P(y\,|\,x) = P(Y = y\,|\,X = x)$, $P(y) = P(Y = y)$, $P((b,s)\,|\,x) = P(Y = (b,s)\,|\,X = x)$ is the EKOP bivariate conditional PMF provided in (2) and $P((b,s)) = P(Y = (b,s))$. For the same parameter set of $\{\alpha,\delta,\varepsilon,\mu\} = \{0.7,0.6,50,20\}$, the MI between $X$ and $Y$ calculated using (13) is 0.708, which quantifies the dependency between the underlying information states and the observed buy and sell trading data.

The relations between $P_c$, MI and PIN in the context of informed trading data will be explored in Section IV, using the VdJ model of Section III – an extended version of the EKOP model.

Posterior probabilities for no event, low and high signals are computed in [5] using some buy-sell scatter plots and data. However, the parameters introduced in this paper in the light of information transmission theory, such as the amount of information about the event types that can be inferred from the number of buy and sell orders, or the probability of correct estimation of various event types for a given model along with the associated optimal decision boundaries, are not studied there.

## III. INFORMATION TRANSMISSION ANALYSIS IN VDJ MODEL

Building on the EKOP framework, the VdJ informed trading model [5] introduces additional flexibility to better capture real-world trading behaviors. By incorporating one more parameter, this extension improves the empirical fit to the observed trading data.

### *A. VdJ Model Structure and Bivariate Distribution*

The probabilistic structure of the VdJ model is shown in Fig. 4. It is essentially the same as the EKOP model in Fig. 1, except that the arrival rates are scaled by a common random variable $W_t$. Conditioned on the event type and $W_t$, the number of buy and sell orders on each day are considered to follow two independent Poisson processes with the bivariate PMF [5]:

$$
\begin{aligned}
&(B_t, S_t) \mid \text{no event}, W_t \sim g_{B_t}(b; W_t\varepsilon) g_{S_t}(s; W_t\varepsilon), \\
&(B_t, S_t) \mid \text{good}, W_t \sim g_{B_t}(b; W_t(\varepsilon + \mu)) g_{S_t}(s; W_t\varepsilon), \\
&(B_t, S_t) \mid \text{bad}, W_t \sim g_{B_t}(b; W_t\varepsilon) g_{S_t}(s; W_t(\varepsilon + \mu)),
\end{aligned}
\tag{14}
$$

where $W_t$ has a unit inverse Gaussian probability density function with parameter $\psi > 0$ :

$$
f_{W_t}(w; \psi) = (2\pi)^{-1/2} \psi e^{\psi^2} w^{-3/2} e^{-\psi^2 (w^{-1} + w)/2}, \quad w > 0, \tag{15}
$$

in which $E[W_t] = 1$ and variance of $W_t$ is $1/\psi^2$ . As $\psi$ approaches infinity, $W_t$ reduces to the constant value of 1 and the VdJ model simplifies to the EKOP model.

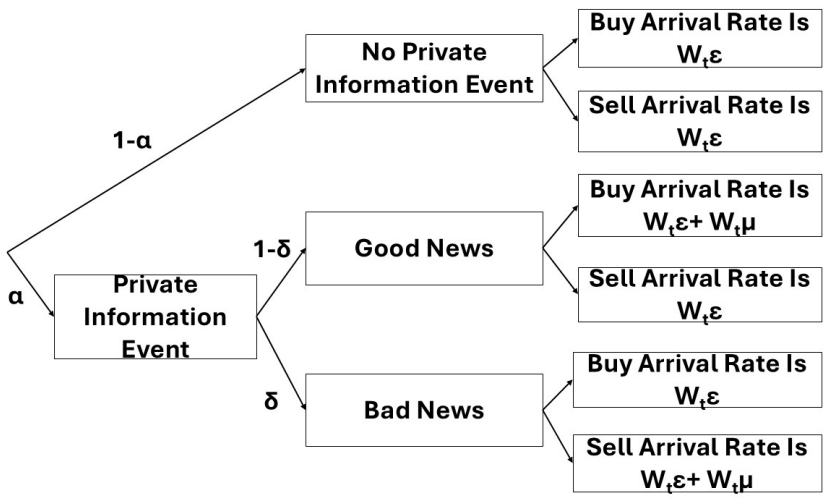

Fig. 4. Probabilistic structure of the VdJ model.

By averaging any of the bivariate PMFs in (14) over $W_t$ using (15), the following bivariate PMF for $B_t$ and $S_t$ is obtained:

$$
h_{B_t, S_t}(b, s; \psi, \lambda_1, \lambda_2) = \frac{\lambda_1^b \lambda_2^s}{b! s!} \left( \frac{\psi^2}{\Delta} \right)^{\frac{b+s}{2}} e^{\psi^2 - \psi\sqrt{\Delta}} \frac{K_{b+s-0.5}(\psi\sqrt{\Delta})}{K_{0.5}(\psi\sqrt{\Delta})}, \tag{16}
$$

where $\Delta = \psi^2 + 2(\lambda_1 + \lambda_2)$ , $K_\eta(.)$ is the modified Bessel function of the second kind and order $\eta$ , and $(\lambda_1, \lambda_2) = (\varepsilon, \varepsilon)$, $(\varepsilon + \mu, \varepsilon)$ or $(\varepsilon, \varepsilon + \mu)$, for no, good or bad information event, respectively. Using (1) and (16), the overall VdJ likelihood function for $T$ days can be written as:

$$
\begin{aligned}
L_{\text{VdJ}} &= \prod\nolimits_{t=1}^{T} [(1 - \alpha) h_{B_t, S_t}(b, s; \psi, \varepsilon, \varepsilon) \\
&+ \alpha(1 - \delta) h_{B_t, S_t}(b, s; \psi, \varepsilon + \mu, \varepsilon) + \alpha\delta h_{B_t, S_t}(b, s; \psi, \varepsilon, \varepsilon + \mu)],
\end{aligned}
\tag{17}
$$

that can be used to calculate the maximum likelihood estimates of the VdJ model parameters $\{\alpha, \delta, \mu, \varepsilon, \psi\}$ from trading data. The VdJ PIN formula can be shown to be the same as the one given in (5).

### *B. Analysis of the VdJ Informed Trading Model Using the Proposed Information Transmission Framework*

Using (6) from the information transmission system framework introduced in Section II.B to study informed stock trading, the MAP estimator to determine each day's even type to be bad, no, and good information events can be written as follows for the VdJ model:

$$
\hat{x} = \underset{x}{\arg\max} [P(X = x) h_{B_t, S_t}(b, s; \psi, \lambda_1, \lambda_2)], \tag{18}
$$

where $h_{B_t, S_t}$ is given in (16) and $(\lambda_1, \lambda_2) = (\varepsilon, \varepsilon)$, $(\varepsilon + \mu, \varepsilon), (\varepsilon, \varepsilon + \mu)$, for $x = 0, 1, -1$, respectively. Note that $\hat{x}$ in (18) is a function of $b$ and $s$. To find the MAP decision boundaries, one can use (7). However, given the complexity of the VdJ bivariate PMF in (16), closed-form equations cannot be found for the decision boundaries in the buy-sell $b$-$s$ plane, and they need to be obtained numerically (by noting that basically they are the intersections of the bivariate PMFs).

To illustrate the proposed framework in the context of the VdJ model, we consider the parameter set of $\{\alpha, \delta, \varepsilon, \mu, \psi\} = \{0.7, 0.6, 50, 20, 2\}$. Fig. 5(a) shows the PMFs of the number of buy and sell orders in the VdJ model for three different information events in (1) and (16), along with the corresponding MAP decision boundaries. There are regions associated with correct estimation of $X$, as well as the overlap regions among the PMFs that represent errors in estimating $X$. Since closed-form equations for the decision boundaries are not available, we use the following formula to calculate the overall probability of correct estimation:

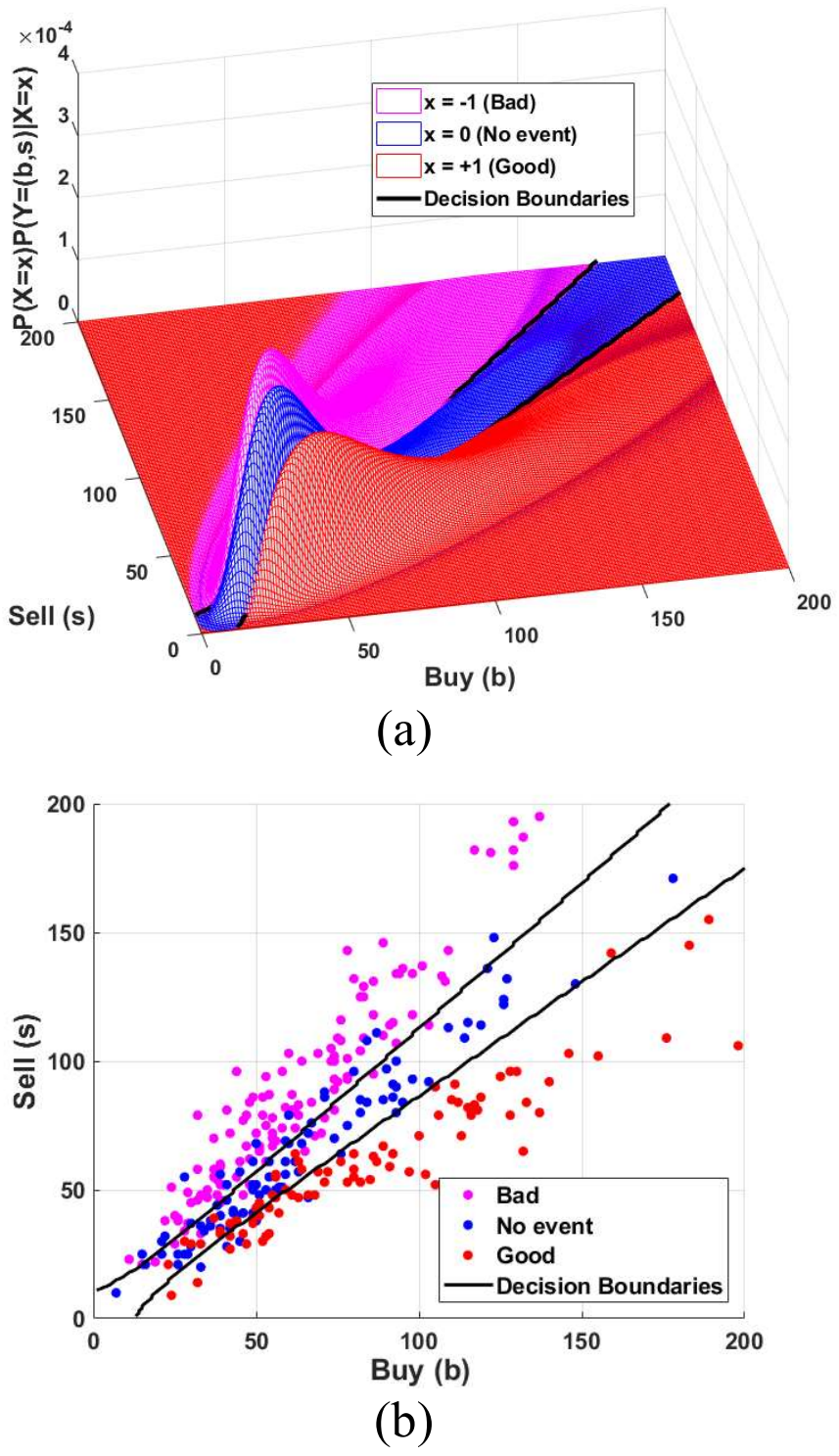

Fig. 5. (a) Probability mass functions of number of buy and sell orders in a VdJ model for three different information events and the corresponding MAP decision boundaries, (b) Scatter plot of the VdJ synthetic data in the buy-sell plane for three different information events together with the MAP decision boundaries.

$$
\begin{aligned}
P_c &= P(\hat{X}(B_t, S_t) = X) = E_{B_t, S_t, X}[\mathbf{1}(\hat{X}(B_t, S_t) = X)] \\
&= \sum_{b=0}^{\infty} \sum_{s=0}^{\infty} \sum_{x \in \{-1, 0, 1\}} \mathbf{1}(\hat{x}(b, s) = x) P(X = x) h_{B_t, S_t}(b, s; \psi, \lambda_1, \lambda_2).
\end{aligned}
\tag{19}
$$

Here $\mathbf{1}(.)$ is the indicator function, that is, $\mathbf{1}(\hat{X} = X) = 1$ if $\hat{X} = X$ and 0 otherwise, $\hat{x}$ is given in (18) and $\lambda_1$ and $\lambda_2$ depend on $x$. Using (19), the overall probability of correct estimation is computed to be 0.75 for the same parameter set of $\{\alpha, \delta, \varepsilon, \mu, \psi\} = \{0.7, 0.6, 50, 20, 2\}$. Additionally, Fig. 5(b) shows scatter plot of the VdJ synthetic data in the buy-sell plane generated for bad, good and no events, together with the MAP decision boundaries. Presence of some data points of each event type in the decision regions of other event types results in the overall $X$ estimation error probability of $1 - P_c = 0.25$ . Finally, the MI between $X$ and $Y = (B_t, S_t)$ is 0.53, calculated using (13), where $P((b, s) \mid x)$ is the VdJ bivariate conditional PMF provided in (16). The MI measures the level of dependency between the underlying information states and the observed buy and sell trading data. The relations between $P_c$ , MI and PIN in the context of informed trading data are studied in the next section.

TABLE II. Basic statistics of PIN, $P_c$ and MI calculated from trading history of 565 US stocks spanned over 17 years

| | Mean | Standard Deviation | Min | Max |
|---|---|---|---|---|
| PIN | 0.14 | 0.071 | 0.018 | 0.65 |
| $P_c$ | 0.92 | 0.082 | 0.49 | 1 |
| MI | 0.71 | 0.22 | 0 | 1.09 |

## IV. NUMERICAL RESULTS USING MULTI-YEAR TRADING HISTORY OF HUNDREDS OF US STOCKS

From the previous sections, we now have an information transmission analysis framework to study informed trading using stock trading data. Our dataset [6] comprises trading history of 565 US stocks over 17 years period from 1994 to 2010, where each year contains at least 250 trading days. For each stock and in each year, we calculate the maximum likelihood estimates of the VdJ parameters $\{\alpha, \delta, \mu, \varepsilon, \psi\}$ using (17). Afterward, the probability of correct estimation of the event type, $P_c$, the mutual information between the events and the observed number of buy and sell orders, MI, and the probability of informed trading, PIN, are all calculated as well, using the equations presented in Section III.

Table II summarizes some basic statistics of PIN, $P_c$ and MI extracted from the dataset. The average PIN is 0.14, indicating that approximately 14% of the trades are based on private information. Furthermore, the mean $P_c$ of 0.92 shows that based on the trading history data, on average the VdJ model can estimate the status of the information event on each day with 92% accuracy.

Fig. 6 presents the scatter plots of PIN and $P_c$ of 565 US stocks for multiple years, together with the fitted regression lines and the scatter plot centroids. We observe that as years progress, the data points become more clustered around the centroid. Additionally, the linear regression slope that represents the correlation level of PIN and $P_c$, varies over years.

To further analyze how PIN and $P_c$ could be related, we use the scatter plot data points such as those shown in Fig. 6, to calculate and graph two additional parameters over years. Fig. 7(left) shows the calculated median pairwise distance between the data points of 565 US stocks in the $P_c$-PIN plane from 1994 to 2010, while Fig. 7(right) presents the calculated slope of linear regression in the $P_c$-PIN plane, for the same stocks and over the same time period. A small value for the median pairwise distance indicates that the data points in a scatterplot are close to each other and form a dense cluster, whereas a more negative linear regression slope implies a stronger negative relation between the associated variables. According to Fig. 7 and as years progress, both parameters decrease until 2008 and then start to increase. This means that the PIN and $P_c$ values are most tightly clustered and also exhibit their most negative relationship at that point.

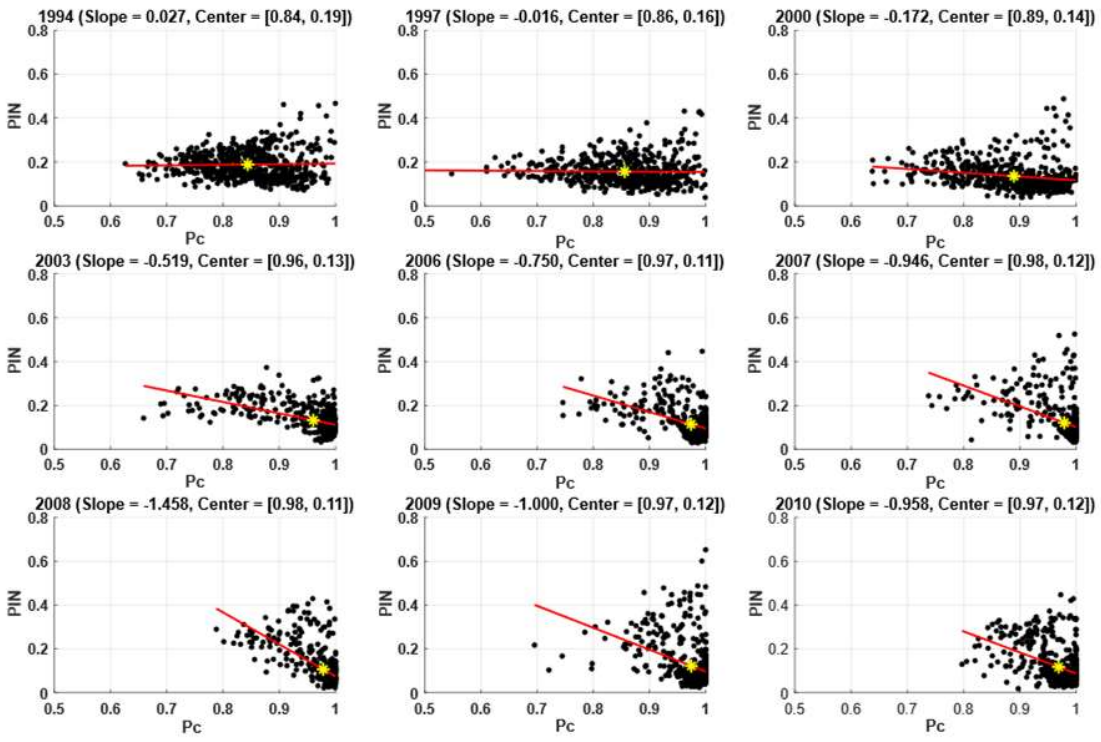

Fig. 6. Scatter plots of PIN and $P_c$ data points of 565 US stocks for several years, along with the regression lines and the scatter plot centroids.

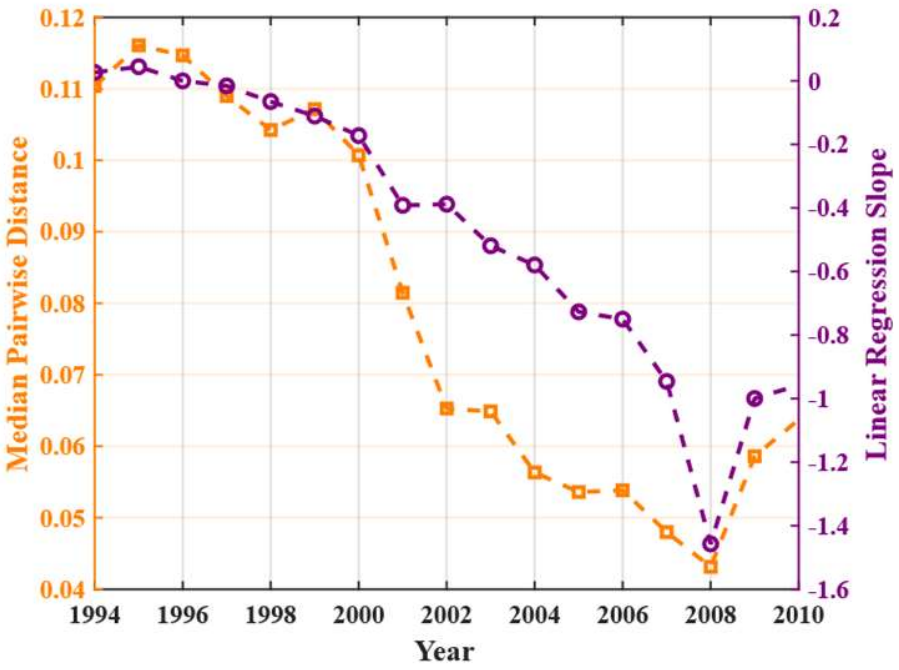

Fig. 7. Variations of two features of the scatter plots of the PIN and $P_c$ data points of 565 US stocks over years: (left) Median pairwise distance, (right) Linear regression slope.

To interpret the trends observed in Fig. 7, let $b_t^{(i)}$ and $s_t^{(i)}$ denote the number of buys and sells, respectively, of the *i*-th stock on the trading day $t$ of a given year, $i = 1, 2, ..., 565$ and $t = 1, 2, ..., T_i$, $T_i \geq 250$. In that year, the average number of daily trades for the *i*-th stock is given by $M_i(\text{year}) = < b_t^{(i)} + s_t^{(i)} >_t$, where $< . >_t$ stands for average over $t$. Further averaging over all the stocks in the same year gives the overall average number of daily trades in that year, i.e., $M(\text{year}) = < M_i(\text{year}) >_i$, which is an indicative of average trading activity. This quantity is plotted in Fig. 8 from 1994 to 2010, which increases until 2008 and then starts to decrease. This trend is consistent with the results in Fig. 7, which displays tighter clustering and more negative relationship between PIN and $P_c$ during the years of higher average trading activity. These findings highlight the dual role of the average trading activity $M$: While its increase enhances $P_c$, it simultaneously reduces the relative visibility of informed trading (as reflected in Fig. 6 by $P_c$ concentrated around high values as well as the decreased PIN values). In other words, when the number of trades is large, it appears that the MAP method more accurately estimates if the daily information event is bad news, no news or good news, leading to higher $P_c$ values. At the same time, a large number of trades also implies a large proportion of uninformed trading activity, since informed trades typically constitute only a minority. Therefore, their impact is diluted within the overwhelming number of uninformed trades, causing PIN values to cluster at lower levels.

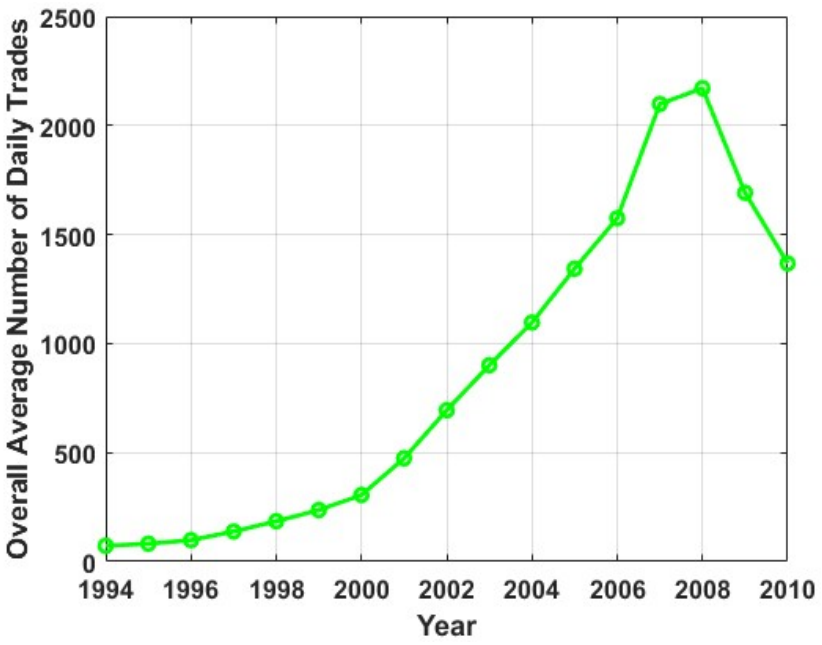

Fig. 8. Variations of the overall average number of daily trades of 565 US stocks over years.

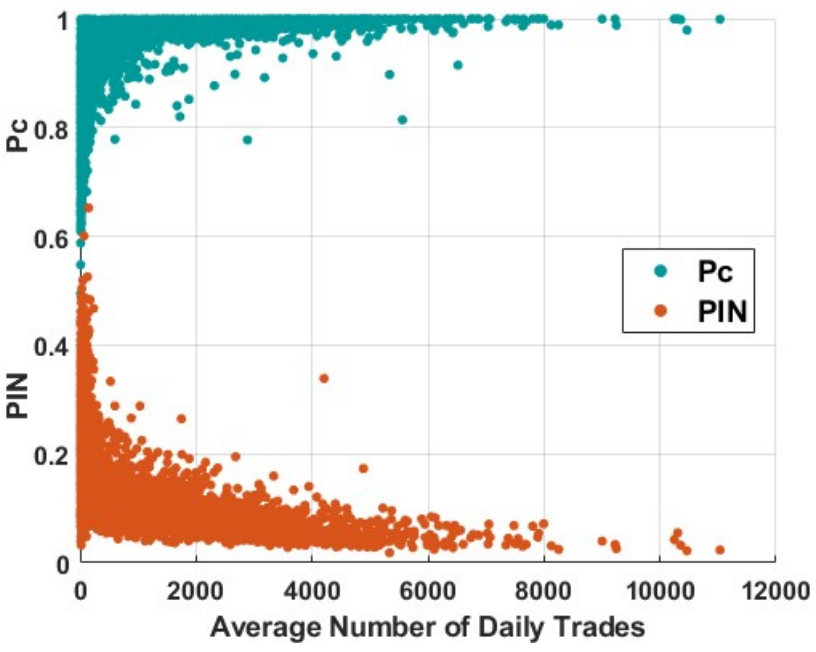

Fig. 9. Scatter plots of $P_c$ (top) and PIN (bottom) of 565 US stocks for 17 years – 1994 to 2010 – versus the average number of daily trades of the stocks.

At the individual stock level, in Fig. 9 we present scatter plots of $P_c$ and PIN for all the 565 stocks across the 17 year period against the average number of daily trades $M_i(\text{year})$, $i = 1, 2, ..., 565$. The results confirm that as $M_i$ increases, $P_c$ approaches higher levels, indicating more accurate information event estimation, while PIN decreases toward smaller values, reflecting the dominance of uninformed trading in large volumes of trading activities.

Up to this point, the information transmission theory parameter $P_c$ is used to model and analyze informed trading using the stock trading dataset. Given the limited available space, conducting a similar thorough analysis on MI, the mutual information between the events and the observed number of buy and sell orders in the trading dataset is not feasible. Therefore, here we just focus on how MI and $P_c$ are possibly related in the context of informed trading and the trading data. Since the MI and $P_c$ both represent the quality of information transmission through a data communication channel, we anticipate a positive relation between the two. In fact, as seen in Fig. 10, a trend of MI increase with $P_c$ increase is visible. Given the apparent similarity of MI and $P_c$, MI-PIN patterns are expected to resemble the $P_c$-PIN patterns presented in this section using the trading data.

One key application of MI is that it forms the basis for computing a fundamental limit in information transmission theory called channel capacity [10]. It represents the maximum amount of information that can be accurately and reliably retrieved. Calculating and analyzing the channel capacity associated with informed trading models and trading data is one of our research goals and will be addressed in future publications.

## V. Conclusion

In this paper, we have studied informed stock trading models and trading data within an information transmission framework. In the developed new framework, we have introduced and studied two metrics: the probability of correct estimation of the information events ($P_c$), and the mutual information (MI) between the information events and the observed number of stocks buy and sell orders. Then we have applied the developed framework and metrics to the EKOP and VdJ models, as well as seventeen years of trading history of over five hundred US stocks. One observation is that for larger trading activities, $P_c$ takes higher values, while PIN converges to smaller levels, reflecting how informed trading becomes less visible within the overwhelming volume of uninformed trades. We have also observed a positive relation between the MI and $P_c$ using the trading data and in the context of informed trading. The introduced approach and its parameters, in conjunction with the probability of informed trading (PIN) parameter, serve as additional tools for characterizing and understanding informed trades and information asymmetry in financial markets.

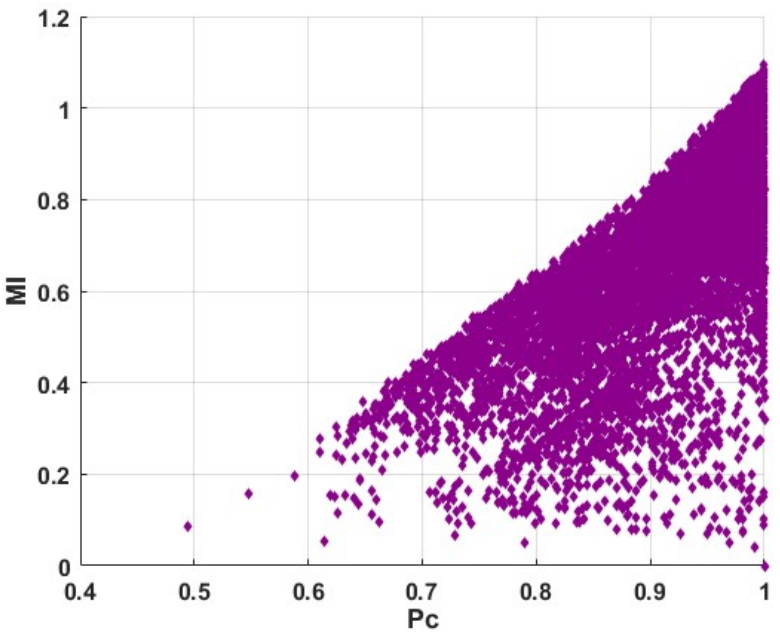

Fig. 10. Scatter plot of MI and $P_c$ data points of 565 US stocks for 17 years from 1994 to 2010.